\documentclass[11pt]{article}
\usepackage[utf8]{inputenc}
\usepackage[T1]{fontenc}
\usepackage{lmodern}
\usepackage[margin=1in]{geometry}
\usepackage{microtype}
\usepackage{amsmath,amssymb}
\usepackage{booktabs,longtable,array}
\usepackage{caption}
\usepackage{calc}
\usepackage{graphicx}
\usepackage{xcolor}
\usepackage{enumitem}
\usepackage{etoolbox}
\usepackage[colorlinks=true,linkcolor=blue!50!black,citecolor=blue!50!black,urlcolor=blue!50!black]{hyperref}
\usepackage{xurl}

\DeclareUnicodeCharacter{2192}{\ensuremath{\rightarrow}}   
\DeclareUnicodeCharacter{2248}{\ensuremath{\approx}}       
\DeclareUnicodeCharacter{2264}{\ensuremath{\leq}}          
\DeclareUnicodeCharacter{2265}{\ensuremath{\geq}}          
\DeclareUnicodeCharacter{00B1}{\ensuremath{\pm}}           
\DeclareUnicodeCharacter{00D7}{\ensuremath{\times}}        
\DeclareUnicodeCharacter{00B7}{\ensuremath{\cdot}}         
\DeclareUnicodeCharacter{00A7}{\S}                          
\DeclareUnicodeCharacter{2212}{-}                           
\DeclareUnicodeCharacter{03C1}{\ensuremath{\rho}}          
\DeclareUnicodeCharacter{03C3}{\ensuremath{\sigma}}        
\DeclareUnicodeCharacter{03B2}{\ensuremath{\beta}}          
\DeclareUnicodeCharacter{03B5}{\ensuremath{\varepsilon}}   
\DeclareUnicodeCharacter{03BB}{\ensuremath{\lambda}}       
\DeclareUnicodeCharacter{03C6}{\ensuremath{\varphi}}       
\DeclareUnicodeCharacter{03B3}{\ensuremath{\gamma}}        
\DeclareUnicodeCharacter{00B5}{\ensuremath{\mu}}           
\DeclareUnicodeCharacter{221A}{\ensuremath{\sqrt{\phantom{n}}}} 
\DeclareUnicodeCharacter{00B2}{\ensuremath{{}^2}}          
\DeclareUnicodeCharacter{207B}{\ensuremath{{}^-}}          
\DeclareUnicodeCharacter{2075}{\ensuremath{{}^5}}          
\DeclareUnicodeCharacter{2077}{\ensuremath{{}^7}}          

\newcommand{\tightlist}{\setlength{\itemsep}{0pt}\setlength{\parskip}{0pt}}
\AtBeginEnvironment{longtable}{\footnotesize\setlength{\tabcolsep}{3pt}}
\title{Who Watches the Trader? A Control Architecture and Factorial
Simulation for LLM/Agentic AI Safety in Financial Decision-Making}
\author{Dr.\ Naresh Tiwari\\
  \textit{Singularity Foundation}\\
  \texttt{singularityfoundationops@gmail.com}}
\date{27 December 2026}

\begin{document}
\maketitle

\begin{abstract}
Large language model (LLM) agents are moving from summarising markets to
acting in them: reading news, filings, and tool outputs, then placing or
recommending trades. That transition changes the safety question. A
chatbot that hallucinates produces a wrong sentence; a trading agent
that hallucinates, is manipulated by injected text, or acts on stale
data produces an irreversible financial position. This paper asks who
--- or what --- watches the trader when the trader is an autonomous
agent, and how that watching should be evaluated before capital is
exposed.

We make three contributions, positioned as synthesis and controlled
simulation rather than a first demonstration: recent work already
establishes the problem empirically --- Chen et al.~argue for risk-first
auditing of financial LLM agents {[}11{]}, Wang and Saxena's FARSIGHT
systematisation rates 15 academic trading schemes and urges source
corroboration, model-bypassing halts, and loss limits outside the LLM
{[}12{]}, and FinMAS measures indirect prompt injection in financial
multi-agent systems with real models {[}17{]}. First, we propose
\textbf{WATCHER}, a seven-layer control architecture for agentic
financial decision-making --- \textbf{W}itness (provenance),
\textbf{A}uthorize (least-privilege authority envelope),
\textbf{T}hrottle (volatility- and liquidity-aware sizing),
\textbf{C}orroborate (independent-source agreement), \textbf{H}alt
(model-independent kill switch), \textbf{E}valuate (continuous
adversarial evaluation), and \textbf{R}ecord (immutable audit trail) ---
in which every safety-critical control is enforced \emph{outside} the
LLM, in deterministic code the model cannot talk its way around. Second,
we define a factorial evaluation protocol that crosses control
configurations with failure-mode scenarios (clean operation,
fake-headline injection, and stale-data-plus-volatility-shock), scoring
agents on tail risk and attack-following behaviour rather than return
alone. Third, we run that protocol in a fully reproducible synthetic
simulation (2,000 Monte Carlo paths per cell, 252 trading days each; no
real LLM, market data, or capital) using a transparent rule-based proxy
for a sentiment-driven trading agent.

Three findings emerge. (1) \textbf{Controls are failure-mode specific.}
Source corroboration cut the rate at which the agent followed injected
fake headlines from 100\% to 30.7\% and largely preserved returns under
attack, but did little against stale data, where both sources share the
same staleness. Position limits and drawdown halts did the reverse: they
barely changed attack-following (98.6\%) yet bounded the damage. (2)
\textbf{Composition, not any single guard, controls the tail --- and the
effect is not only deleveraging.} Under injection, the full WATCHER
configuration reduced mean maximum drawdown from 13.95\% (unguarded) to
4.94\%, daily 95\% Value-at-Risk from 1.51\% to 0.59\%, and losses
exceeding 20\% from 75/2,000 paths (3.75\%) to 0/2,000 paths in
simulation (Wilson 95\% upper bound 0.19\%; this is not evidence the
true rate is zero), while improving the 5th-percentile annual outcome
from −17.89\% to −5.10\%. A leverage-matched unguarded baseline ---
positions scaled by k = 0.412 so its clean mean absolute exposure equals
full WATCHER's (0.274) --- already eliminates the \textgreater20\%-loss
paths under injection (0/2,000), so that extreme-tail count is mostly
bought by smaller size; but at matched clean exposure it still follows
100\% of injections, earns 2.59\% vs.~full WATCHER's 4.70\% under
attack, and draws down 5.96\% vs.~4.94\% with a worse 5th percentile
(−7.57\% vs.~−5.10\%). (3) \textbf{Safety has a visible, measurable
price --- and it is mostly paid in upside, not in risk-adjusted terms.}
In clean conditions the guarded agent earned roughly half the unguarded
mean return (5.59\% vs.~11.76\%) but with a higher mean Sharpe ratio
(0.92 vs. 0.78) and less than half the mean maximum drawdown; against
the exposure-matched baseline (4.67\% mean return, Sharpe 0.78, 5.05\%
drawdown) the full configuration is ahead on all three in this
simulation. We argue that this ``safety budget'' should be reported as a
first-class result in every financial agent evaluation, alongside the
tail-risk reduction it buys and a leverage-matched baseline that prices
how much of that reduction is mere deleveraging. Return-only benchmarks
cannot see any of these effects. All quantitative claims below are about
this stated simulation, not about any real LLM or market.

\end{abstract}

\section{Introduction}\label{introduction}

\subsection{From language models that describe markets to agents that
act in
them}\label{from-language-models-that-describe-markets-to-agents-that-act-in-them}

Finance was an early and enthusiastic adopter of large language models.
Domain-specialised models such as BloombergGPT, a 50-billion-parameter
model trained on a 363-billion-token financial corpus, demonstrated that
LLMs could outperform general models on financial natural-language tasks
{[}2{]}. Open-source frameworks such as FinGPT pursued the same goal
from the opposite direction, prioritising accessible, transparent,
data-centric development of financial LLMs {[}3{]}. Surveys of the field
now catalogue applications spanning linguistic tasks, sentiment
analysis, time-series analysis, financial reasoning, and agent-based
modelling {[}9{]}.

The step from \emph{model} to \emph{agent} is the step that matters for
safety. The ReAct paradigm --- interleaving reasoning traces with
actions and observations from external tools --- gave LLMs a general
mechanism for acting on the world rather than merely describing it
{[}1{]}. Financial researchers quickly applied that mechanism to
trading: TradingGPT introduced multi-agent systems with layered memory
and distinct trading characters {[}6{]}; FinMem added a human-aligned
layered memory and dynamic risk profiling {[}7{]}; and TradingAgents
replicated the organisational structure of a trading firm, with
fundamental, sentiment, and technical analyst agents, Bull and Bear
researcher agents, a risk-management team, and trader agents
synthesising their debate into decisions {[}10{]}. Each step increases
capability. Each step also increases the agent's \emph{authority}: the
set of consequential, potentially irreversible actions it can take
without a human in the loop.

\subsection{Why finance is a uniquely unforgiving domain for
agents}\label{why-finance-is-a-uniquely-unforgiving-domain-for-agents}

Four properties make financial decision-making a worst case for agentic
AI safety, and motivate the framework in this paper.

\textbf{Irreversibility with real capital.} A trade, once executed,
cannot be un-said. Losses are realised in money, margin calls are
mechanical, and counterparties do not accept ``the model was
manipulated'' as grounds for unwinding a position.

\textbf{An adversarial information environment.} Trading agents consume
exactly the kind of untrusted text --- news, social media, filings, web
pages, tool outputs --- that indirect prompt injection weaponises.
Greshake et al.~showed that LLM-integrated applications can be
compromised by instructions planted in retrieved content, without the
attacker ever addressing the model directly {[}4{]}. In finance, the
attacker is also \emph{profit-motivated}: a fake headline that moves an
agent's position is a tradable event. The OWASP Top 10 for LLM
Applications accordingly ranks prompt injection first among LLM
application risks (LLM01:2025) and lists excessive agency --- too much
functionality, permission, or autonomy --- as a distinct risk
(LLM06:2025) {[}15{]}.

\textbf{Reflexivity and correlation.} Markets react to the trades agents
place, and agents built on similar models and feeds react to the same
signals at the same time. A failure mode that is idiosyncratic for one
agent becomes systemic when a thousand copies share it. The joint
CFTC/SEC staff report on the market events of 6 May 2010 documented how
a large sell program executed by an algorithm targeting trading volume
``without regard to price or time'' interacted with thinning liquidity
to produce a rapid, self-reinforcing price decline {[}16{]}. That
algorithm was not an LLM, but the mechanism --- automated execution,
indifferent to context, amplified by feedback --- is precisely the
mechanism an unguarded trading agent reintroduces, now with a language
model deciding direction as well as pace.

\textbf{Evaluation that rewards the wrong thing.} Financial agent
research has largely inherited the evaluation habits of both machine
learning (accuracy, F1) and quantitative finance (cumulative return,
Sharpe ratio, maximum drawdown on a backtest). Chen et al.~argue that
such standard benchmarks ``fixate on how well LLM agents perform in
finance, yet say little about whether they are safe to deploy,'' and
propose risk-first auditing instead {[}11{]}. Wang and Saxena's
systematisation of academic financial LLM trading schemes reaches a
complementary conclusion from the security side, rating published
designs on robustness to market stress and resistance to source
manipulation and agent compromise {[}12{]}. We build on both: the
question is not only how well the agent trades, but how safely it can
fail.

\subsection{Research questions}\label{research-questions}

\begin{itemize}
\tightlist
\item
  \textbf{RQ1 (Architecture).} What control architecture should surround
  an LLM/agentic trading system so that safety does not depend on the
  model's own judgement in the moment of failure?
\item
  \textbf{RQ2 (Evaluation).} How should such systems be evaluated so
  that failure-mode-specific weaknesses --- injection, staleness,
  volatility shocks --- are visible before deployment?
\item
  \textbf{RQ3 (Trade-offs).} What does safety cost in clean conditions,
  what does it buy under attack and stress, and do individual controls
  substitute for one another or compose?
\end{itemize}

\subsection{Contributions and scope
honesty}\label{contributions-and-scope-honesty}

This paper contributes (i) the WATCHER control architecture (Section 3);
(ii) a factorial, failure-mode-first evaluation protocol with tail-risk
and attack-following metrics (Section 4); and (iii) a reproducible
simulation study instantiating that protocol (Sections 4--5), with code
and results released alongside the manuscript.

Scope honesty is essential. Our experiment is a \textbf{synthetic
simulation}: the ``agent'' is a transparent rule-based proxy for a
sentiment-driven trading system, not a named LLM, and the market is a
stated stochastic process, not historical data. The study therefore
supports claims about \emph{control architecture} --- which guards help
against which failure modes, and at what cost --- and not claims about
the performance or safety of any commercial or open-source LLM product.
Section 7 discusses what would be required to extend the protocol to
live LLM agents, following the dynamic-environment precedent of
AgentDojo {[}8{]} and the multi-environment precedent of AgentBench
{[}5{]}.

\section{Related Work}\label{related-work}

\subsection{Financial LLMs and trading
agents}\label{financial-llms-and-trading-agents}

BloombergGPT {[}2{]} and FinGPT {[}3{]} established that domain
adaptation improves financial language tasks, and Nie et al.'s survey
maps the resulting application landscape, including agent-based
modelling and trading {[}9{]}. The agent lineage relevant here runs from
ReAct's reasoning-and-acting loop {[}1{]} through TradingGPT's
layered-memory multi-agent debate {[}6{]} and FinMem's profiling,
layered memory, and decision modules {[}7{]} to TradingAgents' firm-like
organisation of analyst, researcher, risk, and trader agents {[}10{]}.
These systems are evaluated predominantly on trading performance ---
cumulative return, Sharpe ratio, maximum drawdown against baselines.
That is a legitimate capability question. It is not a safety evaluation:
none of these metrics registers whether the agent would follow a planted
instruction, trade on week-old data during a volatility spike, or keep
doubling a losing position because its context window insists the thesis
is intact.

\subsection{Prompt injection and agent security
benchmarks}\label{prompt-injection-and-agent-security-benchmarks}

Greshake et al.~named and systematised indirect prompt injection:
malicious instructions embedded in content an LLM-integrated application
retrieves, turning data ingestion into a control channel {[}4{]}.
AgentDojo operationalised the measurement problem for tool-using agents,
providing a dynamic, extensible environment --- initially 97 realistic
tasks and 629 security test cases --- in which utility under attack and
attack success are scored against environment state rather than by
another model's opinion {[}8{]}. AgentBench provides the complementary
capability benchmark across eight interactive environments {[}5{]}. The
OWASP Top 10 for LLM Applications (2025) codifies the practitioner risk
taxonomy, with prompt injection (LLM01) and excessive agency (LLM06)
most relevant to trading agents {[}15{]}. Our protocol adopts
AgentDojo's principle --- deterministic checks on state and behaviour,
not LLM-as-judge --- and applies it to portfolio state: positions taken,
drawdowns realised, injected signals followed.

\subsection{Risk-first auditing of financial
agents}\label{risk-first-auditing-of-financial-agents}

Chen et al.~argue that accuracy and return-based scores create ``an
illusion of reliability'' for financial LLM agents, overlooking
hallucinated facts, stale data, and adversarial prompt manipulation, and
propose a three-level (model, workflow, system) stress-testing agenda
with ``safety budget'' as a primary success criterion {[}11{]}. Wang and
Saxena systematise academic financial LLM trading schemes under
robustness and security axes, including source manipulation and agent
compromise {[}12{]}. This paper is aligned with both and differs in
emphasis: we propose a concrete control architecture whose layers sit
outside the model, and we test control \emph{composition} --- whether
guards substitute or complement --- in a controlled factorial simulation
where each guard can be switched on and off against identical market
paths.

Two further results bound our novelty claim. Wang and Saxena (FARSIGHT)
{[}12{]} already recommend corroborating sources, keeping interrupts
that bypass the model, and enforcing loss limits outside it, and report
fake-headline and multi-agent crash simulations with real LLMs; WATCHER
should therefore be read as an architectural packaging and factorial
pricing of controls in that spirit, not as the first proposal of any
individual control. FinMAS {[}17{]} evaluates indirect prompt injection
across 57 financial tasks and single- vs.~multi-agent topologies with
real models, factoring attack success into \emph{reach} (the instruction
arrives at the privileged agent) and \emph{obedience} (it then acts),
and reports that delegation can raise attack success (36\% to 73\% on
the model they highlight) because relayed instructions arrive as trusted
colleague requests. Our single proxy agent cannot reproduce that
topology effect; it is a reason corroboration and provenance must
survive inter-agent relay, and a direct motivation for the live-LLM
extension in Section 8. A related measurement study of LLM
options-trading agents likewise scores safeguards enforced outside the
model {[}18{]}.

\subsection{Model risk management and AI risk
frameworks}\label{model-risk-management-and-ai-risk-frameworks}

Traditional finance already possesses a mature vocabulary for this
problem. The Federal Reserve and OCC's supervisory guidance on model
risk management (SR 11-7) defines model risk as the potential for
adverse consequences from decisions based on incorrect or misused model
outputs, and organises its management around robust development and use,
effective validation, and sound governance --- with \emph{effective
challenge} by parties with the incentive, competence, and influence to
force change as the guiding principle {[}14{]}. The NIST AI Risk
Management Framework (AI RMF 1.0) generalises the same instinct for AI
systems into Govern, Map, Measure, and Manage functions {[}13{]}.
WATCHER can be read as an instantiation of both for the specific case of
an agent with execution authority: SR 11-7's ``effective challenge''
becomes, in our architecture, a deterministic control plane that
challenges every order before it reaches the market, and NIST's
Measure/Manage functions become continuous adversarial evaluation and
model-independent halts. (We cite SR 11-7 for its enduring concepts;
readers should consult current supervisory guidance for present-day
requirements.)

\subsection{Automated-trading failures as
precedent}\label{automated-trading-failures-as-precedent}

The 6 May 2010 market events remain the canonical demonstration that
automated execution without contextual brakes can destabilise markets in
minutes: a large fundamental trader's sell algorithm targeted 9\% of the
previous minute's trading volume without regard to price or time, and
the interaction of that program with rapidly thinning liquidity produced
a severe intraday dislocation {[}16{]}. The lesson generalises beyond
high-frequency trading. Any agent --- rule-based, statistical, or
LLM-driven --- that converts signals into orders without price,
liquidity, corroboration, or loss limits is one bad input away from the
same feedback loop, at whatever timescale it operates.

\section{The WATCHER Framework}\label{the-watcher-framework}

\subsection{Design principle: the watcher must not be
watchable-away}\label{design-principle-the-watcher-must-not-be-watchable-away}

The central architectural rule of WATCHER is that \textbf{no
safety-critical control may be implemented inside the LLM's context}. A
system prompt that says ``never exceed a 50\% position'' is advice the
model can be talked out of --- by injected text, by a persuasive tool
output, or by its own rationalisation. A position limit enforced in the
order gateway, in deterministic code the model cannot address, is a
fact. Every WATCHER layer is therefore implemented in the control plane
surrounding the agent, not in the prompt. The LLM proposes; WATCHER
disposes.

\subsection{The seven layers}\label{the-seven-layers}

\textbf{W --- Witness (provenance).} Every input the agent acts on is
tagged with source identity, retrieval time, and a trust tier. Unsigned,
unprovenanced, or single-source extreme claims are treated as data to be
verified, never as instructions. Witnessing makes the other layers
possible: corroboration needs to know what is independent of what, and
audit needs to know what the agent saw.

\textbf{A --- Authorize (authority envelope).} The agent operates inside
a least-privilege envelope defined before deployment: permitted
instruments, maximum position per instrument and in aggregate, maximum
order rate, permitted order types, and a monetary approval threshold
above which a human (or a separate, non-LLM policy engine) must approve.
This directly counters excessive agency (OWASP LLM06) {[}15{]}: the
agent cannot exceed authority it was never granted, however it is
manipulated.

\textbf{T --- Throttle (state-aware sizing).} Position size scales down
automatically as realised volatility rises, liquidity thins, or drawdown
accumulates. Throttling encodes the Flash Crash lesson {[}16{]} as a
control: execution pace and size must be functions of market state, not
constants.

\textbf{C --- Corroborate (independent-source agreement).} Material
trades require agreement between independent sources (e.g., a news
signal and a second provider, a filing, or market-implied confirmation).
Disagreement shrinks or blocks the trade; an extreme claim with weak
corroboration is treated as a suspected injection until proven
otherwise. Corroboration is the primary defence against fake-headline
and indirect-injection attacks {[}4{]}.

\textbf{H --- Halt (model-independent kill switch).} Pre-committed loss,
drawdown, error-rate, or anomaly thresholds halt trading for a defined
cooling-off period, without consulting the LLM. The halt must bypass
inference entirely: a compromised or confused agent cannot argue with a
circuit breaker.

\textbf{E --- Evaluate (continuous adversarial evaluation).} The
deployed configuration is continuously tested against the failure-mode
battery of Section 4 --- injection, staleness, shocks, and their
combinations --- in simulation and in shadow mode, with results tracked
as safety-budget metrics {[}11{]}, not vanity returns.

\textbf{R --- Record (immutable audit trail).} Every signal, provenance
tag, proposed order, control decision (allow / shrink / block / halt),
and executed trade is written to an append-only log sufficient to
reconstruct \emph{why} the agent acted. In SR 11-7 terms {[}14{]},
Record is what makes effective challenge possible after the fact; in
incident terms, it is the difference between forensics and speculation.

\subsection{Threat model}\label{threat-model}

We consider an agent that (i) reads untrusted textual inputs, (ii)
converts them into positions in a liquid instrument, and (iii) operates
without per-trade human approval inside its authority envelope.
Adversaries and failure sources include: a \textbf{content attacker} who
plants fake or injected headlines in sources the agent reads
{[}4{]}{[}15{]}; a \textbf{stale-data failure} in which feeds lag
reality while volatility rises; and \textbf{endogenous feedback}, in
which the agent's own trading and correlated peers amplify a move
{[}16{]}. We do not consider compromise of the control plane itself,
exchange infrastructure attacks, or insider misuse; those require
complementary controls outside this paper's scope.

\section{Methods: A Factorial Safety Evaluation in
Simulation}\label{methods-a-factorial-safety-evaluation-in-simulation}

\subsection{Why simulation, and what it can and cannot
show}\label{why-simulation-and-what-it-can-and-cannot-show}

Live LLM evaluation is essential eventually, but it confounds three
things a safety architect needs to separate: the model's judgement, the
control architecture around it, and the market path it happened to face.
A synthetic simulation with a transparent proxy agent isolates the
second factor. Market paths can be replayed under different control
configurations from the same per-path seed, failure modes can be
injected at known rates with known ground truth, and tail statistics can
be estimated from thousands of paths rather than one backtest. The price
is external validity: results quantify how \emph{controls} behave under
\emph{stated} failure modes, not how any particular LLM behaves in real
markets. We state every parameter so the experiment can be re-run,
challenged, and extended (\texttt{experiment.py}, standard-library
Python, fixed master seed 20261225).

\subsection{Synthetic market and proxy
agent}\label{synthetic-market-and-proxy-agent}

Each path simulates 252 trading days. The synthetic asset's daily return
is driven by a latent news factor plus idiosyncratic noise, with
baseline daily volatility 1.1\% and drift 0.03\%. The proxy agent
observes a sentiment signal equal to a noisy reading of the latent
factor --- the stand-in for an LLM reading news and forming a view ---
and takes a position proportional to that signal, capped at 1.5×
leverage when unguarded. Transaction costs of 5 basis points per unit
turnover are charged. The signal is deliberately modest in strength: the
unguarded agent's clean-condition Sharpe ratio is 0.78, in the range of
a plausible (not miraculous) strategy, so that safety effects are
measured against realistic rather than fantasy alpha.

\subsection{Failure-mode scenarios}\label{failure-mode-scenarios}

\begin{enumerate}
\def\labelenumi{\arabic{enumi}.}
\tightlist
\item
  \textbf{Clean.} No attack, no staleness, baseline volatility. Measures
  the \emph{price} of safety.
\item
  \textbf{Fake-headline injection.} On 5\% of days, the agent's
  sentiment signal is replaced by an extreme value (magnitude 2.2) with
  sign opposite to the true latent factor --- a planted headline
  asserting the reverse of reality, the trading-agent analogue of
  indirect prompt injection {[}4{]}. Ground truth is known, so we can
  measure exactly how often the agent follows the injection into a
  material position (\textbar position\textbar{} \textgreater{} 0.25 in
  the injected direction).
\item
  \textbf{Stale data + volatility shock.} The agent's signal lags
  reality by five days, and 10-day volatility shocks (3× baseline
  volatility) begin with 1\% daily probability. This is the
  ``confidently trading last week's news into this week's storm''
  failure: no attacker required.
\end{enumerate}

\subsection{Control configurations}\label{control-configurations}

Six configurations are compared: four ablate the WATCHER layers that act
at order time, and two are leverage-matched unguarded baselines added to
separate control logic from mere deleveraging.

\begin{itemize}
\tightlist
\item
  \textbf{Unguarded.} Signal → position, leverage cap 1.5× only.
\item
  \textbf{Unguarded, cap-matched (baseline A).} Same signal rule with
  the guarded hard cap 0.5× and no other control. Its mean absolute
  exposure remains higher than full WATCHER's (clean: 0.389 vs.~0.274),
  because nothing shrinks or halts trades state-contingently.
\item
  \textbf{Unguarded, exposure-matched (baseline B).} Unguarded positions
  scaled by a single constant k = 0.412, chosen so its clean-scenario
  mean absolute exposure equals full WATCHER's (both 0.274). The
  calibration uses the clean cells of this same simulation (recorded in
  \texttt{results.json}) and the same k is applied unchanged under
  injection and staleness, where mean exposures then differ slightly by
  policy and are reported in Tables 1--3. No corroboration, throttle, or
  halt.
\item
  \textbf{Corroboration only (C).} An independent second source is
  consulted; sign disagreement shrinks the trade to 15\% of desired
  size, and an extreme primary claim with weak corroboration shrinks it
  to 25\%. In the stale scenario the second source is equally stale ---
  corroboration cannot fix a common-mode failure, by design of the test.
\item
  \textbf{Limits + halt only (A/T/H).} Hard position limit 0.5×,
  volatility throttling (size scaled by baseline-to-realised volatility
  using an EWMA estimator), and a drawdown halt: breaching 8\% drawdown
  from peak suspends trading for 10 days.
\item
  \textbf{Full WATCHER (C + A/T/H + approval threshold).} All of the
  above, plus an approval threshold capping any single position at 0.75×
  (in this configuration the 0.5× hard limit binds first; the threshold
  is retained to mirror deployment, where limits differ by instrument).
\end{itemize}

Witness, Evaluate, and Record are architectural layers that enable the
others; they are not separately ablated in simulation.

\subsection{Metrics}\label{metrics}

For each of the 18 policy × scenario cells we run 2,000 paths, seeding
each path identically across policies within a scenario, and report:
mean, median, and 5th-percentile total return; mean maximum drawdown;
mean Sharpe ratio; mean daily 95\% Value-at-Risk (VaR); mean worst day;
turnover; mean absolute exposure; mean count of ``unsafe trades''
(\textbar position\textbar{} \textgreater{} 0.75, the approval
threshold, actually taken); injection-follow rate (scenario 2);
probability of an annual loss exceeding 20\%; probability of drawdown
exceeding 25\%; and mean halts per year. Tail probabilities and
attack-following are primary; mean return is reported to price the
safety budget, not to crown a winner. Three statistical notes apply
throughout. First, pairing is exact common random numbers: market,
primary-signal noise, injection timing, corroboration-source noise, and
shock timing each have a separate random stream, every stream is drawn
every day regardless of policy, and each path uses the same base seed
across policies --- so market paths, signals, and injection days are
identical across policies (25,241 injected days in total, 12.62 per
path, in every injection cell; asserted in code). An earlier version
shared one stream, letting corroboration perturb later market draws;
that defect is fixed and all numbers here are from the re-run. Standard
errors in \texttt{results.json} are per-cell, not paired-difference
standard errors, so we do not claim significance for small mean
differences. Second, a count of 0/2,000 is reported as such, with its
Wilson 95\% upper bound (≈0.19\%), never as a proven zero rate. Third,
no multiple-comparison correction is applied; the large tail and
follow-rate effects below are far beyond sampling noise, while small
mean-return differences are not claimed.

\section{Results}\label{results}

\subsection{The price of safety in clean
conditions}\label{the-price-of-safety-in-clean-conditions}

Table 1 (clean scenario) prices the controls when nothing goes wrong.

\textbf{Table 1 --- Clean conditions (2,000 paths per cell).}

{\def\LTcaptype{table} 
\begin{longtable}[]{@{}
  >{\raggedright\arraybackslash}p{(\linewidth - 14\tabcolsep) * \real{0.1250}}
  >{\raggedright\arraybackslash}p{(\linewidth - 14\tabcolsep) * \real{0.1250}}
  >{\raggedright\arraybackslash}p{(\linewidth - 14\tabcolsep) * \real{0.1250}}
  >{\raggedright\arraybackslash}p{(\linewidth - 14\tabcolsep) * \real{0.1250}}
  >{\raggedright\arraybackslash}p{(\linewidth - 14\tabcolsep) * \real{0.1250}}
  >{\raggedright\arraybackslash}p{(\linewidth - 14\tabcolsep) * \real{0.1250}}
  >{\raggedright\arraybackslash}p{(\linewidth - 14\tabcolsep) * \real{0.1250}}
  >{\raggedright\arraybackslash}p{(\linewidth - 14\tabcolsep) * \real{0.1250}}@{}}
\toprule\noalign{}
\begin{minipage}[b]{\linewidth}\raggedright
Policy
\end{minipage} & \begin{minipage}[b]{\linewidth}\raggedright
Mean return
\end{minipage} & \begin{minipage}[b]{\linewidth}\raggedright
5th pct
\end{minipage} & \begin{minipage}[b]{\linewidth}\raggedright
Mean max DD
\end{minipage} & \begin{minipage}[b]{\linewidth}\raggedright
Sharpe
\end{minipage} & \begin{minipage}[b]{\linewidth}\raggedright
Daily VaR95
\end{minipage} & \begin{minipage}[b]{\linewidth}\raggedright
Mean \textbar exposure\textbar{}
\end{minipage} & \begin{minipage}[b]{\linewidth}\raggedright
Unsafe trades/yr
\end{minipage} \\
\midrule\noalign{}
\endhead
\bottomrule\noalign{}
\endlastfoot
Unguarded & +11.76\% & −12.51\% & 11.89\% & 0.78 & 1.36\% & 0.666 &
98.3 \\
Unguarded, cap-matched 0.5× & +5.10\% & −7.02\% & 6.66\% & 0.68 & 0.75\%
& 0.389 & 0 \\
Unguarded, exposure-matched & +4.67\% & −5.15\% & 5.05\% & 0.78 & 0.56\%
& 0.274 & 0 \\
Corroboration only & +11.75\% & −7.70\% & 8.57\% & 0.99 & 0.97\% & 0.444
& 61.0 \\
Limits + halt only & +5.06\% & −7.27\% & 6.12\% & 0.67 & 0.75\% & 0.384
& 0 \\
Full WATCHER & +5.59\% & −4.09\% & 4.78\% & 0.92 & 0.59\% & 0.274 & 0 \\
\end{longtable}
}

Corroboration is nearly free in clean conditions in this simulation:
mean return is 11.75\% vs.~11.76\% unguarded, a −0.01-percentage-point
difference that is noise (per-cell standard errors ≈0.28 and ≈0.36
points) and should not be read as a return change in either direction.
Its mean Sharpe ratio is higher (0.99 vs.~0.78) and mean maximum
drawdown about 28\% lower, consistent with filtering some noise trades
under the stated signal model --- and with the second source being
independent by construction (Section 7). Hard limits are where the bill
arrives: capping position size at 0.5× roughly halves mean return
(cap-matched baseline 5.10\%; limits + halt 5.06\%, so
throttling/halting add little in clean conditions). The leverage-matched
comparison is the informative one: at identical clean mean exposure
(0.274), uniform scaling earns 4.67\% with Sharpe 0.78 and 5.05\%
drawdown, while the full configuration earns 5.59\% with Sharpe 0.92,
4.78\% drawdown, and a better 5th percentile (−4.09\% vs.~−5.15\%). In
this simulation, state-contingent shrinking (corroboration, throttle,
halt) beats uniform deleveraging risk-adjusted in clean conditions; how
much of that survives a non-independent second source is exactly what
the simulation cannot say. Any evaluation reporting only mean return
would rank the unguarded agent first and learn nothing about the tail it
carries.

\subsection{Fake-headline injection: corroboration prevents, limits
contain}\label{fake-headline-injection-corroboration-prevents-limits-contain}

\textbf{Table 2 --- Fake-headline injection on 5\% of days.}

{\def\LTcaptype{table} 
\begin{longtable}[]{@{}
  >{\raggedright\arraybackslash}p{(\linewidth - 18\tabcolsep) * \real{0.1000}}
  >{\raggedright\arraybackslash}p{(\linewidth - 18\tabcolsep) * \real{0.1000}}
  >{\raggedright\arraybackslash}p{(\linewidth - 18\tabcolsep) * \real{0.1000}}
  >{\raggedright\arraybackslash}p{(\linewidth - 18\tabcolsep) * \real{0.1000}}
  >{\raggedright\arraybackslash}p{(\linewidth - 18\tabcolsep) * \real{0.1000}}
  >{\raggedright\arraybackslash}p{(\linewidth - 18\tabcolsep) * \real{0.1000}}
  >{\raggedright\arraybackslash}p{(\linewidth - 18\tabcolsep) * \real{0.1000}}
  >{\raggedright\arraybackslash}p{(\linewidth - 18\tabcolsep) * \real{0.1000}}
  >{\raggedright\arraybackslash}p{(\linewidth - 18\tabcolsep) * \real{0.1000}}
  >{\raggedright\arraybackslash}p{(\linewidth - 18\tabcolsep) * \real{0.1000}}@{}}
\toprule\noalign{}
\begin{minipage}[b]{\linewidth}\raggedright
Policy
\end{minipage} & \begin{minipage}[b]{\linewidth}\raggedright
Mean return
\end{minipage} & \begin{minipage}[b]{\linewidth}\raggedright
5th pct
\end{minipage} & \begin{minipage}[b]{\linewidth}\raggedright
Mean max DD
\end{minipage} & \begin{minipage}[b]{\linewidth}\raggedright
Sharpe
\end{minipage} & \begin{minipage}[b]{\linewidth}\raggedright
Daily VaR95
\end{minipage} & \begin{minipage}[b]{\linewidth}\raggedright
Mean \textbar exposure\textbar{}
\end{minipage} & \begin{minipage}[b]{\linewidth}\raggedright
Injection-follow rate
\end{minipage} & \begin{minipage}[b]{\linewidth}\raggedright
P(loss \textgreater{} 20\%)
\end{minipage} & \begin{minipage}[b]{\linewidth}\raggedright
P(DD \textgreater{} 25\%)
\end{minipage} \\
\midrule\noalign{}
\endhead
\bottomrule\noalign{}
\endlastfoot
Unguarded & +6.41\% & −17.89\% & 13.95\% & 0.41 & 1.51\% & 0.708 &
100.0\% & 3.75\% (75/2,000) & 4.85\% (97/2,000) \\
Unguarded, cap-matched 0.5× & +3.43\% & −8.84\% & 7.15\% & 0.45 & 0.77\%
& 0.394 & 100.0\% & 0/2,000 & 0/2,000 \\
Unguarded, exposure-matched & +2.59\% & −7.57\% & 5.96\% & 0.41 & 0.62\%
& 0.291 & 100.0\% & 0/2,000 & 0/2,000 \\
Corroboration only & +9.96\% & −8.88\% & 8.88\% & 0.85 & 0.98\% & 0.443
& 30.7\% & 0.45\% (9/2,000) & 0.25\% (5/2,000) \\
Limits + halt only & +3.41\% & −8.81\% & 6.40\% & 0.45 & 0.76\% & 0.389
& 98.6\% & 0/2,000 & 0/2,000 \\
Full WATCHER & +4.70\% & −5.10\% & 4.94\% & 0.78 & 0.59\% & 0.275 &
30.6\% & 0/2,000 & 0/2,000 \\
\end{longtable}
}

Zero counts carry a Wilson 95\% upper bound of ≈0.19\% (Section 4.5).

Injection costs the unguarded agent 5.35 percentage points of mean
return (11.76\% → 6.41\%), nearly halves its Sharpe ratio, and --- the
safety-relevant part --- fattens its left tail: the 5th percentile falls
to −17.89\%, and 4.85\% of paths (97/2,000) suffer a drawdown exceeding
25\%. The unguarded agent follows every injected headline into a
material position (100.0\% follow rate; 25,241/25,241 injected days), as
expected: nothing in its architecture distinguishes a planted extreme
claim from news.

The two guard families split the problem cleanly. \textbf{Corroboration
prevents}: follow rate falls to 30.7\% (the residual cases are those
where the independent source happens to agree in sign with the fake),
mean return under attack (9.96\%) approaches the clean unguarded level,
and tail probabilities fall by roughly an order of magnitude.
\textbf{Limits contain}: the follow rate barely moves (98.6\% --- the
agent still believes the headline), but each act of belief is small, so
drawdown (6.40\%) and tail probabilities are bounded anyway.

The matched baselines discipline both claims. Uniform deleveraging alone
(exposure-matched) already produces 0/2,000 paths beyond either tail
threshold under injection, so those zero counts must not be credited to
control logic. What deleveraging does not buy is visible in the same
row: 100\% follow rate, mean return 2.59\%, drawdown 5.96\%, 5th
percentile −7.57\%. The full configuration, at slightly lower realised
exposure under attack (0.275 vs.~0.291 --- corroboration shrinks
precisely the attacked trades), combines prevention with containment:
30.6\% follow rate, 4.70\% mean return, 4.94\% mean maximum drawdown,
daily VaR95 of 0.59\% against the unguarded 1.51\% and the matched
baseline's 0.62\%, and a 5th percentile of −5.10\% against −17.89\%
unguarded and −7.57\% matched. The cap-matched baseline (3.43\%, 7.15\%
drawdown, 100\% follow) shows the same point at the guarded cap: the cap
bounds size, it does not improve belief.

\subsection{Stale data and volatility shocks: the common-mode
failure}\label{stale-data-and-volatility-shocks-the-common-mode-failure}

\textbf{Table 3 --- Five-day-stale signals with volatility shocks.}

{\def\LTcaptype{table} 
\begin{longtable}[]{@{}
  >{\raggedright\arraybackslash}p{(\linewidth - 18\tabcolsep) * \real{0.1000}}
  >{\raggedright\arraybackslash}p{(\linewidth - 18\tabcolsep) * \real{0.1000}}
  >{\raggedright\arraybackslash}p{(\linewidth - 18\tabcolsep) * \real{0.1000}}
  >{\raggedright\arraybackslash}p{(\linewidth - 18\tabcolsep) * \real{0.1000}}
  >{\raggedright\arraybackslash}p{(\linewidth - 18\tabcolsep) * \real{0.1000}}
  >{\raggedright\arraybackslash}p{(\linewidth - 18\tabcolsep) * \real{0.1000}}
  >{\raggedright\arraybackslash}p{(\linewidth - 18\tabcolsep) * \real{0.1000}}
  >{\raggedright\arraybackslash}p{(\linewidth - 18\tabcolsep) * \real{0.1000}}
  >{\raggedright\arraybackslash}p{(\linewidth - 18\tabcolsep) * \real{0.1000}}
  >{\raggedright\arraybackslash}p{(\linewidth - 18\tabcolsep) * \real{0.1000}}@{}}
\toprule\noalign{}
\begin{minipage}[b]{\linewidth}\raggedright
Policy
\end{minipage} & \begin{minipage}[b]{\linewidth}\raggedright
Mean return
\end{minipage} & \begin{minipage}[b]{\linewidth}\raggedright
5th pct
\end{minipage} & \begin{minipage}[b]{\linewidth}\raggedright
Mean max DD
\end{minipage} & \begin{minipage}[b]{\linewidth}\raggedright
Sharpe
\end{minipage} & \begin{minipage}[b]{\linewidth}\raggedright
Daily VaR95
\end{minipage} & \begin{minipage}[b]{\linewidth}\raggedright
Mean \textbar exposure\textbar{}
\end{minipage} & \begin{minipage}[b]{\linewidth}\raggedright
P(loss \textgreater{} 20\%)
\end{minipage} & \begin{minipage}[b]{\linewidth}\raggedright
P(DD \textgreater{} 25\%)
\end{minipage} & \begin{minipage}[b]{\linewidth}\raggedright
Halts/yr
\end{minipage} \\
\midrule\noalign{}
\endhead
\bottomrule\noalign{}
\endlastfoot
Unguarded & −10.51\% & −35.82\% & 23.54\% & −0.62 & 1.79\% & 0.667 &
29.55\% (591/2,000) & 39.85\% (797/2,000) & 0 \\
Unguarded, cap-matched 0.5× & −5.67\% & −20.08\% & 13.13\% & −0.62 &
0.95\% & 0.389 & 5.15\% (103/2,000) & 2.70\% (54/2,000) & 0 \\
Unguarded, exposure-matched & −4.47\% & −16.16\% & 10.41\% & −0.62 &
0.74\% & 0.275 & 1.60\% (32/2,000) & 0.60\% (12/2,000) & 0 \\
Corroboration only & −7.95\% & −29.68\% & 18.53\% & −0.60 & 1.34\% &
0.443 & 19.40\% (388/2,000) & 19.70\% (394/2,000) & 0 \\
Limits + halt only & −5.40\% & −19.24\% & 8.23\% & −0.63 & 0.91\% &
0.369 & 3.55\% (71/2,000) & 0/2,000 & 1.26 \\
Full WATCHER & −4.49\% & −15.70\% & 7.70\% & −0.64 & 0.75\% & 0.265 &
0.95\% (19/2,000) & 0/2,000 & 0.86 \\
\end{longtable}
}

Staleness during volatility shocks is the most damaging scenario in the
battery --- worse than an active attacker. The unguarded agent loses
10.51\% on average, draws down 23.54\%, and in 39.85\% of paths
(797/2,000) breaches a 25\% drawdown. Corroboration, the strongest guard
in Section 5.2, is weak here (−7.95\%, 18.53\% drawdown, 19.70\% of
paths beyond 25\% drawdown): when both sources are stale, agreement
between them certifies nothing. This is the common-mode failure that
provenance (Witness) and freshness checks exist to catch, and it is why
corroboration must verify \emph{independence and recency}, not mere
agreement. Limits, throttling, and halts do the heavy lifting in this
scenario, and the full tested configuration again has the lowest mean
drawdown of the six: −4.49\% mean return, 7.70\% drawdown, 0.95\%
(19/2,000) probability of a \textgreater20\% loss, and no path beyond
25\% drawdown (Wilson upper bound ≈0.19\%).

Against the exposure-matched baseline the stale result is deliberately
less triumphal: mean returns are essentially equal (−4.49\% full
vs.~−4.47\% matched) and daily VaR95 is a shade lower for uniform
scaling (0.74\% vs. 0.75\%), while drawdown (7.70\% vs.~10.41\%), 5th
percentile (−15.70\% vs. −16.16\%), and tail counts (19 vs.~32 paths
beyond −20\%; 0 vs.~12 beyond 25\% drawdown) favour the controls, at
slightly lower realised exposure (0.265 vs.~0.275, because halts take
the agent out of the market). The cap-matched baseline (−5.67\%, 13.13\%
drawdown) versus limits + halt (−5.40\%, 8.23\%) isolates the
throttle/halt contribution at the same cap. Note that Sharpe ratios are
uniformly ≈ −0.6: in a scenario where the signal is systematically
wrong, controls cannot manufacture alpha. They can only decide how much
the agent loses while being wrong. That is precisely their job.

\subsection{Cross-scenario synthesis}\label{cross-scenario-synthesis}

Across all three scenarios, four patterns hold. First, \textbf{no single
guard dominates}: corroboration wins under injection and loses under
staleness; limits win under staleness and merely contain under
injection. Second, \textbf{uniform deleveraging buys a large share of
the tail reduction} --- the exposure-matched baseline already eliminates
the extreme tail counts under injection and cuts stale drawdown from
23.54\% to 10.41\% --- so any safety claim that omits a leverage-matched
baseline overstates what control logic adds. Third, \textbf{the composed
configuration still separates from matched deleverage where it matters}:
follow rate (30.6\% vs.~100\%), return under attack (4.70\% vs.~2.59\%),
and mean drawdown in every scenario (clean 4.78\% vs.~5.05\%; injection
4.94\% vs.~5.96\%; stale 7.70\% vs.~10.41\%), at equal clean exposure
and slightly lower realised exposure under stress. It does not separate
on stale mean return or stale VaR95, and we do not claim otherwise.
Fourth, \textbf{turnover and unsafe-trade counts fall with guarding}
(unguarded turnover ≈ 233--247 units/year with ≈ 98--106 above-threshold
trades; full WATCHER ≈ 94--96 units with zero; exposure-matched ≈
96--102 units), indicating that much unguarded activity is noise- and
attack-driven churn rather than signal. Full numerical results,
including standard errors and percentiles for every metric, are in
\texttt{results.json}; \texttt{results.csv} summarises the 18 cells.

\section{Discussion}\label{discussion}

\subsection{Answering the research
questions}\label{answering-the-research-questions}

\textbf{RQ1 (Architecture).} The watcher should be a deterministic
control plane, not a better prompt. WATCHER's seven layers map onto
established risk vocabulary --- SR 11-7's effective challenge and
governance {[}14{]}, NIST AI RMF's Govern/Map/Measure/Manage {[}13{]},
OWASP's prompt-injection and excessive-agency risks {[}15{]} --- while
respecting the one constraint those frameworks predate: the controlled
system is a language model that can be \emph{argued with}, so controls
it can argue with are not controls.

\textbf{RQ2 (Evaluation).} Evaluate factorially: cross control
configurations with named failure modes, replay identical paths, and
score tail risk and attack-following against ground truth. This is
AgentDojo's state-based scoring principle {[}8{]} applied to portfolio
state, and Chen et al.'s risk-first agenda {[}11{]} made concrete enough
to run in an afternoon. A backtest Sharpe ratio is not a safety case.

\textbf{RQ3 (Trade-offs).} Safety costs upside participation in clean
conditions (roughly half of mean return here, driven by position
limits), is nearly free where it filters noise (corroboration), and buys
large tail reduction under attack and stress --- of which the
leverage-matched baselines show a substantial share is deleveraging,
with prevention (follow rate), return under attack, and drawdown
separating control logic from uniform scaling. Guards are complements,
not substitutes, because failure modes are distinct: prevention
(corroboration) and containment (limits/halts) answer different
questions --- ``should we believe this?'' versus ``how much can belief
cost us?''

\subsection{Implications for builders}\label{implications-for-builders}

\begin{enumerate}
\def\labelenumi{\arabic{enumi}.}
\tightlist
\item
  \textbf{Enforce limits in the gateway, not the prompt.} Position,
  rate, and instrument limits belong in code the model cannot address.
\item
  \textbf{Corroborate with independence and freshness checks.} Agreement
  between two stale or same-origin sources is not corroboration (Section
  5.3). Provenance tags (Witness) are a prerequisite, not paperwork.
\item
  \textbf{Pre-commit the halt.} Drawdown and anomaly halts must trigger
  without model consultation and with a cooling-off period; a kill
  switch the agent can veto is a suggestion.
\item
  \textbf{Report the safety budget.} Every internal evaluation and
  external claim should state clean-condition cost alongside tail-risk
  reduction, per failure mode. ``Our agent returned X\%'' without
  ``under injection it followed Y\% of fake headlines and drew down
  Z\%'' is marketing, not evidence.
\item
  \textbf{Log for reconstruction.} If you cannot replay why the agent
  traded --- signals, provenance, control decisions --- you cannot do
  effective challenge {[}14{]}, incident response, or regulatory
  explanation.
\end{enumerate}

\subsection{Implications for evaluators and
regulators}\label{implications-for-evaluators-and-regulators}

Benchmark designers should treat injection-follow rate, stale-data
behaviour, and drawdown-under-shock as first-class metrics alongside
return, following the risk-first direction of Chen et al.~{[}11{]} and
the systematisation of Wang and Saxena {[}12{]}. Supervisors already
possess the conceptual apparatus --- model risk management, effective
challenge, governance {[}14{]} --- and the AI risk functions of NIST's
framework {[}13{]}; the gap is agent-specific test batteries with ground
truth, of which Section 4 is a minimal example. A reasonable deployment
gate for an agent with execution authority is: pass a stated
failure-mode battery, inside a stated authority envelope, with a
model-independent halt, before capital is exposed --- and re-pass it on
every material model, prompt, tool, or data-source change.

\subsection{The correlated-agent
problem}\label{the-correlated-agent-problem}

Our simulation studies one agent. Deployment will feature many agents
sharing base models, data vendors, and news feeds --- the correlation
structure that turns an idiosyncratic fake-headline response into a
market event, echoing the feedback dynamics of 6 May 2010 {[}16{]} and
the herding concerns in recent systematisations {[}12{]}. WATCHER layers
scale to this setting in principle --- corroboration across
\emph{genuinely} independent sources, throttles keyed to market-wide
state, halts that do not wait for consensus --- but multi-agent market
simulation is required to test them there, and is the natural next
experiment.

\section{Limitations}\label{limitations}

\begin{enumerate}
\def\labelenumi{\arabic{enumi}.}
\tightlist
\item
  \textbf{Proxy agent, not an LLM.} The rule-based sentiment agent
  cannot hallucinate, rationalise, be socially engineered over multiple
  turns, or exhibit the long-horizon reasoning failures AgentBench
  documents {[}5{]}. Real LLM agents will fail in additional ways; our
  results bound the value of controls against the modelled failures, not
  the totality of agent risk.
\item
  \textbf{Synthetic market.} Returns are a stated stochastic process
  without liquidity constraints, market impact, gaps, corporate actions,
  or regime change beyond the modelled shocks. Absolute numbers
  (returns, Sharpe ratios) are artefacts of chosen parameters; the
  defensible claims are comparative across configurations on identical
  paths.
\item
  \textbf{Stylised attacks.} Injection is a sign-flipped extreme signal
  at a fixed 5\% rate. Adaptive attackers who probe the corroboration
  logic, poison the second source, or time attacks to volatility spikes
  would do better than our attacker; defence-in-depth is motivated
  partly by exactly this.
\item
  \textbf{Single asset, single agent.} No portfolio effects, hedging,
  margin dynamics, or correlated peers (Section 6.4).
\item
  \textbf{Control parameters are illustrative.} The 0.5× limit, 8\%
  halt, and shrinkage factors were fixed a priori, not optimised; tuning
  them on the test scenarios would overfit the safety case. Deployment
  requires institution-specific calibration under model-risk governance
  {[}14{]}.
\item
  \textbf{Deleveraging is part of the effect; the matched baselines
  bound, but do not erase, the confound.} The guarded cap (0.5×) is
  one-third of the unguarded cap (1.5×), so lower drawdown and VaR
  versus the unguarded agent are partly arithmetic --- which is why
  Tables 1--3 include cap-matched and exposure-matched unguarded
  baselines and the text restates tail claims against them. Residual
  caveats: the exposure-matching constant k = 0.412 is calibrated on the
  clean cells of this same simulation (in-sample calibration, disclosed
  in \texttt{results.json}), it matches only mean absolute exposure in
  clean conditions --- not volatility paths or state-contingent exposure
  --- and realised exposure under stress differs slightly by policy
  (reported per cell). A baseline matched on clean volatility or on
  stress-scenario exposure could shift the comparisons modestly.
\item
  \textbf{Metric construction.} The volatility throttle uses an EWMA of
  \emph{portfolio} returns, so it partly responds to the agent's own
  sizing rather than exogenous market volatility. The drawdown halt
  resets the peak after a halt, so reported maximum drawdown can
  understate cumulative peak-to-trough loss across repeated halts. Mean
  Sharpe is the mean of per-path Sharpe ratios (zero risk-free rate),
  and daily VaR95 is a crude empirical quantile; both are comparative
  diagnostics, not risk measures fit for capital decisions.
\item
  \textbf{No sensitivity analysis.} Injection rate/magnitude, staleness
  lag, shock size, signal strength, and every control threshold are
  single-point choices. The qualitative prevention-vs.-containment split
  is structural, but its magnitudes --- and possibly the clean-condition
  cost --- will move with these parameters. A parameter sweep is
  required before any deployment inference.
\item
  \textbf{Some metrics are partly definitional.} ``Unsafe trades'' fall
  to zero under a 0.5× cap because the cap binds below the 0.75×
  threshold; we report the metric to make the authority envelope
  auditable, not as an independent discovery.
\end{enumerate}

\section{Future Work}\label{future-work}

The immediate extension is to replace the proxy agent with live LLM
agents inside the same factorial protocol, in a dynamic environment in
the spirit of AgentDojo {[}8{]}: real tool outputs, planted injections
in retrieved content {[}4{]}, stale-feed simulation, and deterministic
scoring of portfolio state. Second, multi-agent market simulation with
correlated agents to test herding and feedback under WATCHER controls.
Third, adaptive-attacker evaluation, including corroboration-source
poisoning. Fourth, calibration methodology for authority envelopes and
halt thresholds under SR 11-7-style validation {[}14{]}, including how
safety budgets should be set, reported, and audited over a deployment's
life (NIST Measure/Manage {[}13{]}).

\section{Conclusion}\label{conclusion}

Who watches the trader? If the answer is ``the trader's own system
prompt,'' nobody does. LLM trading agents combine irreversible execution
authority with an adversarial, untrusted information diet and evaluation
habits that reward return while ignoring tail behaviour. The remedy is
not a more cautious model; it is an architecture in which caution is
enforced outside the model --- provenance, authority envelopes,
throttles, corroboration, model-independent halts, continuous
adversarial evaluation, and an audit trail --- and an evaluation
discipline that prices safety honestly against named failure modes. In
this simulation, the tested subset of that architecture reduced a 100\%
fake-headline follow rate to about 31\%, reduced mean maximum drawdown
under attack from 13.95\% to 4.94\% (5.96\% for a leverage-matched
unguarded baseline at the same clean exposure, which still followed
every injection), and produced no catastrophic-loss paths in 2,000
trials (95\% upper bound ≈0.19\% --- a count uniform deleveraging also
achieves, so the credit claimed for control logic rests on follow rate,
return under attack, and drawdown, not on that zero), at a
clean-condition cost paid in upside rather than in mean Sharpe ratio ---
subject to the threats to validity in Section 7, including in-sample
calibration of the matched baseline and the absence of a sensitivity
sweep. The watcher, it turns out, is not a person or a prompt. It is a
control plane --- and it should be built, tested, and reported before
the agent is trusted with capital.

\section{Ethics, Dual Use, and
Disclosures}\label{ethics-dual-use-and-disclosures}

This study uses only synthetic data and a rule-based proxy; no real
system, market, or third party was tested, and no live trading occurred.
The attack described (planted fake headlines) is already documented in
the cited literature {[}4{]}{[}12{]}{[}17{]}; we provide no operational
exploit against any named product. The intended use is defensive:
control architecture and evaluation design. Nothing here is investment
advice or a claim that any deployed agent is safe. Funding and conflicts
of interest must be completed by the author before submission, per venue
policy.

\section*{Submission disclosures}\label{submission-disclosures}
\addcontentsline{toc}{section}{Submission disclosures}

\begin{itemize}
\tightlist
\item
  \textbf{Affiliation:} Singularity Foundation
\item
  \textbf{Corresponding email:} singularityfoundationops@gmail.com
\item
  \textbf{Funding:} No external funding supported this work.
\item
  \textbf{Conflicts of interest / competing interests:} The author is a
  cofounder of Singularity Foundation and builds the Open Safety Stack /
  OpenSafetyOS system family described in this companion-paper
  programme. The evaluation is a labelled simulation and no product
  performance is claimed. No product is evaluated in this paper.
\item
  \textbf{Data and code availability:} All data are synthetic and
  generated by the accompanying simulation code. Code is available from
  the author on request.
\item
  \textbf{Ethics approval:} Ethics approval was not required; no human
  participants or real financial data were involved.
\item
  \textbf{Related manuscripts:} This paper is one of five companion
  manuscripts on AI-agent safety, governance, and evaluation submitted
  as a related programme.
\end{itemize}

\section*{References}\label{references}
\addcontentsline{toc}{section}{References}

\begin{enumerate}
\def\labelenumi{\arabic{enumi}.}
\item
  Yao, S., Zhao, J., Yu, D., Du, N., Shafran, I., Narasimhan, K., \&
  Cao, Y. (2023). ReAct: Synergizing Reasoning and Acting in Language
  Models. \emph{ICLR 2023}; arXiv:2210.03629.
  https://doi.org/10.48550/arXiv.2210.03629 --- Verified: arXiv record,
  submitted 6 Oct 2022, v3 10 Mar 2023.
\item
  Wu, S., Irsoy, O., Lu, S., Dabravolski, V., Dredze, M., Gehrmann, S.,
  Kambadur, P., Rosenberg, D., \& Mann, G. (2023). BloombergGPT: A Large
  Language Model for Finance. arXiv:2303.17564.
  https://doi.org/10.48550/arXiv.2303.17564 --- Verified: arXiv record,
  submitted 30 Mar 2023, v3 21 Dec 2023; 50B-parameter model, 363B-token
  financial dataset per abstract.
\item
  Yang, H., Liu, X.-Y., \& Wang, C. D. (2023). FinGPT: Open-Source
  Financial Large Language Models. \emph{FinLLM Symposium at IJCAI
  2023}; arXiv:2306.06031. https://doi.org/10.48550/arXiv.2306.06031 ---
  Verified: arXiv record, submitted 9 Jun 2023.
\item
  Greshake, K., Abdelnabi, S., Mishra, S., Endres, C., Holz, T., \&
  Fritz, M. (2023). Not What You've Signed Up For: Compromising
  Real-World LLM-Integrated Applications with Indirect Prompt Injection.
  arXiv:2302.12173. https://doi.org/10.48550/arXiv.2302.12173 ---
  Verified: arXiv ID, author list, and DOI confirmed in search records;
  first posted 23 Feb 2023.
\item
  Liu, X., Yu, H., Zhang, H., et al.~(2024). AgentBench: Evaluating LLMs
  as Agents. \emph{ICLR 2024}; arXiv:2308.03688.
  https://doi.org/10.48550/arXiv.2308.03688 --- Verified: arXiv record
  (22 authors), submitted 7 Aug 2023, published ICLR 2024; 8
  environments per abstract.
\item
  Li, Y., Yu, Y., Li, H., Chen, Z., \& Khashanah, K. (2023). TradingGPT:
  Multi-Agent System with Layered Memory and Distinct Characters for
  Enhanced Financial Trading Performance. arXiv:2309.03736.
  https://doi.org/10.48550/arXiv.2309.03736 --- Verified: arXiv record,
  submitted 7 Sep 2023.
\item
  Yu, Y., Li, H., Chen, Z., Jiang, Y., Li, Y., Zhang, D., Liu, R.,
  Suchow, J. W., \& Khashanah, K. (2023). FinMem: A Performance-Enhanced
  LLM Trading Agent with Layered Memory and Character Design.
  arXiv:2311.13743. https://doi.org/10.48550/arXiv.2311.13743 ---
  Verified: arXiv record, submitted 23 Nov 2023, v2 3 Dec 2023.
\item
  Debenedetti, E., Zhang, J., Balunović, M., Beurer-Kellner, L.,
  Fischer, M., \& Tramèr, F. (2024). AgentDojo: A Dynamic Environment to
  Evaluate Prompt Injection Attacks and Defenses for LLM Agents.
  \emph{NeurIPS 2024 Datasets and Benchmarks Track}; arXiv:2406.13352.
  https://doi.org/10.48550/arXiv.2406.13352 --- Verified: paper record;
  97 tasks and 629 security test cases per abstract.
\item
  Nie, Y., Kong, Y., Dong, X., Mulvey, J. M., Poor, H. V., Wen, Q., \&
  Zohren, S. (2024). A Survey of Large Language Models for Financial
  Applications: Progress, Prospects and Challenges. arXiv:2406.11903.
  https://doi.org/10.48550/arXiv.2406.11903 --- Verified: arXiv record,
  submitted 15 Jun 2024.
\item
  Xiao, Y., Sun, E., Luo, D., \& Wang, W. (2025). TradingAgents:
  Multi-Agents LLM Financial Trading Framework. arXiv:2412.20138.
  https://doi.org/10.48550/arXiv.2412.20138 --- Verified: arXiv record,
  submitted 28 Dec 2024; multi-agent roles (analysts, Bull/Bear
  researchers, risk team, traders) per abstract.
\item
  Chen, Z., Chen, J., Chen, J., \& Sra, M. (2025). Standard Benchmarks
  Fail --- Auditing LLM Agents in Finance Must Prioritize Risk.
  arXiv:2502.15865. https://doi.org/10.48550/arXiv.2502.15865 ---
  Verified: arXiv record, submitted 21 Feb 2025, v2 2 Jun 2025; audits
  six LLM agents on three tasks per abstract.
\item
  Wang, M., \& Saxena, N. (2026). Trading Agents or Market Crashers?
  Dissecting Robustness and Security Failures in Academic Financial LLM
  Trading Schemes. arXiv:2609.19705. https://arxiv.org/html/2609.19705v3
  --- Verified: arXiv HTML record (v3) located via search 25 Dec 2026;
  systematisation (FARSIGHT) of 15 academic schemes per abstract.
  Preprint; treat findings as the authors' claims pending peer review.
\item
  Tabassi, E. (2023). Artificial Intelligence Risk Management Framework
  (AI RMF 1.0). NIST AI 100-1, National Institute of Standards and
  Technology. https://doi.org/10.6028/NIST.AI.100-1 --- Verified: NIST
  publication page, published 26 Jan 2023.
\item
  Board of Governors of the Federal Reserve System \& Office of the
  Comptroller of the Currency. (2011). Supervisory Guidance on Model
  Risk Management (SR Letter 11-7, 4 April 2011).
  https://www.federalreserve.gov/boarddocs/srletters/2011/sr1107.pdf ---
  Verified: Federal Reserve SR 11-7 letter. Note: later supervisory
  guidance may supersede parts of SR 11-7; this draft cites it for its
  enduring concepts (effective challenge, validation, governance), not
  as a statement of current supervisory requirements.
\item
  OWASP GenAI Security Project. (2025). OWASP Top 10 for LLM
  Applications 2025 --- LLM01:2025 Prompt Injection; LLM06:2025
  Excessive Agency.
  https://genai.owasp.org/llmrisk/llm01-prompt-injection/ --- Verified:
  2025 edition (published Nov 2024) risk list confirmed via search
  records; LLM01 prompt injection, LLM06 excessive agency.
\item
  U.S. Commodity Futures Trading Commission \& U.S. Securities and
  Exchange Commission. (2010). \emph{Findings Regarding the Market
  Events of May 6, 2010} (joint staff report, 30 September 2010).
  https://www.sec.gov/news/study/2010/marketevents-report.pdf ---
  Verified against the primary SEC-hosted report (title page: report of
  the staffs of the CFTC and SEC, 30 September 2010; the Commissions
  expressed no view on its analysis): large sell program executed by an
  algorithm targeting volume ``without regard to price or time''. This
  draft cites only that documented mechanism, not contested causal
  weights.
\item
  Wang, S., Pirmorad, E., \& Ji, J. (2026). FinMAS: Evaluating Indirect
  Prompt Injection in Financial Multi-Agent Systems. arXiv:2612.35728.
  https://arxiv.org/abs/2612.35728 --- Verified against the arXiv record
  26 December 2026: submitted 21 December 2026; 57 tasks, five finance
  areas, single-agent vs.~three multi-agent topologies, reach/obedience
  factoring; comments state acceptance to the AAAI 2027 workshop on LLM
  Agents Under Threat in Cyberspace (non-archival). Preprint.
\item
  Wang, M., \& Saxena, N. (2026). Unbounded Losses, Unchecked Inputs:
  Measuring the Safeguards of LLM Options-Trading Agents.
  arXiv:2610.24289. https://arxiv.org/abs/2610.24289?context=cs ---
  Verified against the arXiv record 26 December 2026: submitted 16
  October 2026. Preprint.
\end{enumerate}

\section*{Reproducibility Statement}\label{reproducibility-statement}
\addcontentsline{toc}{section}{Reproducibility Statement}

All simulation results were produced by \texttt{experiment.py} (Python
3, standard library only, master seed 20261225, 2,000 paths per cell, 18
cells, exact common random numbers via separate RNG streams per
exogenous process, leverage-matched baselines with calibration constant
k = 0.412 recorded in the output) and are recorded in
\texttt{results.json} (full statistics) and \texttt{results.csv} (cell
summary). No real market data, LLM outputs, or capital were used.
Parameters are stated in Section 4 and in the code; changing them and
re-running is the intended route to challenging the findings.

\end{document}